\documentclass[11pt,a4paper]{article}
\usepackage[utf8]{inputenc}
\usepackage[T1]{fontenc}
\usepackage[english]{babel}
\usepackage{amsmath,amssymb,amsthm,bm}
\usepackage{graphicx,subcaption}
\usepackage[margin=2.55cm]{geometry}
\usepackage{orcidlink}
\newcommand{\HT}{H_T}
\newcommand{\HS}{H_S}
\newcommand{\HE}{H_E}
\newcommand{\HSE}{H_{SE}}
\newtheorem{proposition}{Proposition}[section]
\newtheorem{theorem}[proposition]{Theorem}
\theoremstyle{definition}
\newtheorem{definition}[proposition]{Definition}
\title{Environmental Connectivity and Superstatistical Representability in Finite Ising Systems}
\author{Michel Aguilera\orcidlink{0000-0002-3049-668X}\\ \footnotesize Department of Physics, Universidad T\'ecnica Federico Santa Mar\'ia, Av. Espa\~na 1680, Valpara\'iso 2390123, Chile}
\date{}
\begin{document}
\maketitle
\begin{abstract}
This study examines when the exact marginal of a finite Ising subsystem can be expressed as a positive mixture of Gibbs distributions defined by its internal Hamiltonian. It distinguishes uniformity within each energy shell, quantified by $D_{\mathrm{shell}}$, from representability of the weights across shells. The first condition is necessary but not sufficient; the second can be tested through the truncated Hausdorff moment problem for equally spaced spectra. For a symmetric four-spin star, this study establishes that representability is equivalent to $\eta_\beta\leq\beta$: when this condition holds, an explicit two-temperature mixture exists, and when it fails, no positive mixture exists. A parameter-space figure visualizes this boundary for several environmental path lengths; its classification follows from the analytic criterion.
\end{abstract}

\section{Introduction}
A finite system's marginal distribution may differ from the Gibbs distribution associated with its internal Hamiltonian. One possible description is a positive mixture of Gibbs states at different inverse temperatures. Such a representation requires one and the same mixing measure to describe all microstates; observing thermal fluctuations alone does not establish that such a measure exists.

Superstatistics was introduced as a positive superposition of Boltzmann factors weighted by a distribution of inverse temperatures \cite{beckcohen2003}. In finite systems, studies of small magnets have shown that allowing temperature variation can improve phenomenological fits, while other examples show that fluctuating temperature does not by itself determine the form of a marginal distribution \cite{herron2021,davisoutside2022}. Far\'ias and Davis obtained an exact marginal for a subsystem of a periodic Ising chain and showed that their example does not admit a superstatistical representation \cite{fariasdavis2023}. In this study, that chain serves as a discrete counterexample, and its obstruction is expressed through log-convexity of the microstate weights.

This study asks how changes in environmental connectivity affect superstatistical representability when the subsystem Hamiltonian is held fixed. There are two tests. First, configurations with the same internal energy must have equal probability. Second, the resulting weights across energy levels must arise from one positive measure over inverse temperatures. $D_{\mathrm{shell}}$ quantifies failure of the first test. The second test uses discrete log-convexity and the truncated Hausdorff moment criterion. For the symmetric star, an exact necessary-and-sufficient condition, $\eta_\beta\leq\beta$, is established.

The periodic-chain marginal used below was derived by Far\'ias and Davis; in this study, it serves as a finite-level test of positive-mixture representability \cite{fariasdavis2023}. Related work studies fundamental-temperature criteria for superstatistics \cite{davisfarias2026}. The contribution of this study is the separation of shell symmetry from the moment condition, the connectivity examples for distinct obstructions, and the necessary-and-sufficient representability boundary for the symmetric four-spin star. The present analysis does not classify arbitrary graph environments.

\section{Model and marginal distributions}
Consider an Ising graph $G=(V,\mathcal E)$ whose vertices are partitioned into a subsystem $S$ and environment $E$, with $V=S\sqcup E$. In the absence of external fields, write
\begin{align}
\HT(\bm s,\bm e)&=\HS(\bm s)+\HE(\bm e)+\HSE(\bm s,\bm e),\\
\HS(\bm s)&=-\sum_{\{i,j\}\in\mathcal E_{SS}}J_{ij}s_i s_j,\\
\HE(\bm e)&=-\sum_{\{a,b\}\in\mathcal E_{EE}}K_{ab}e_a e_b,\\
\HSE(\bm s,\bm e)&=-\sum_{\{i,a\}\in\mathcal E_{SE}}L_{ia}s_i e_a.
\end{align}
The environment consists of explicit degrees of freedom in the composite system; it need not be an ideal thermal reservoir. The subsystem marginal is obtained by summing over environmental configurations.

\begin{figure}[htbp]
\centering
\begin{subfigure}[c]{.40\linewidth}\centering\includegraphics[width=\linewidth]{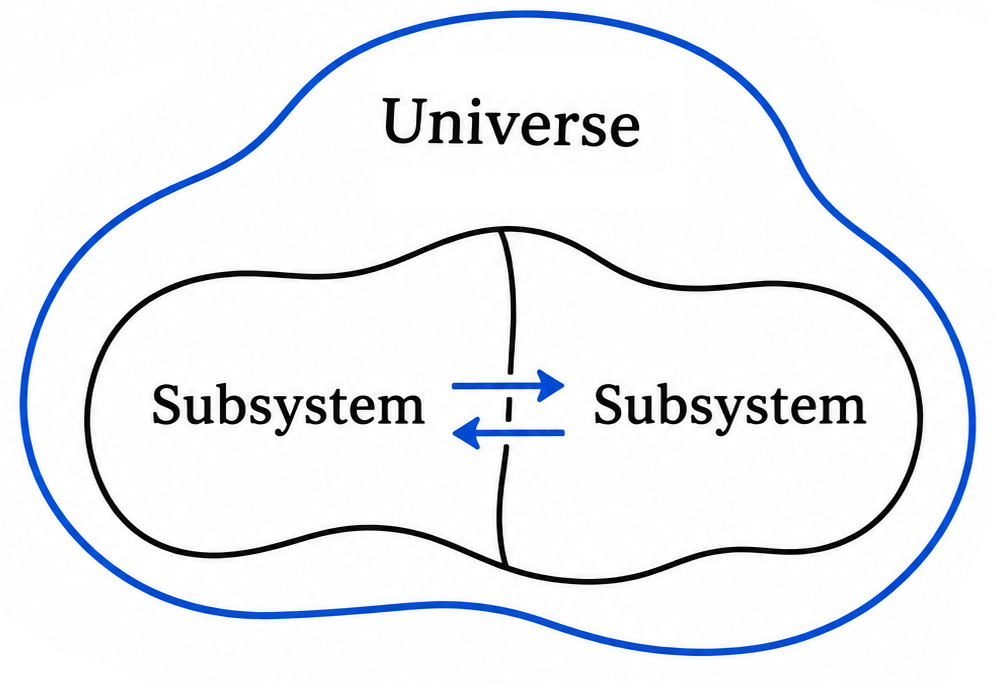}\caption{Composite system and reservoirs.}\end{subfigure}\hfill
\begin{subfigure}[c]{.57\linewidth}\centering\includegraphics[width=\linewidth]{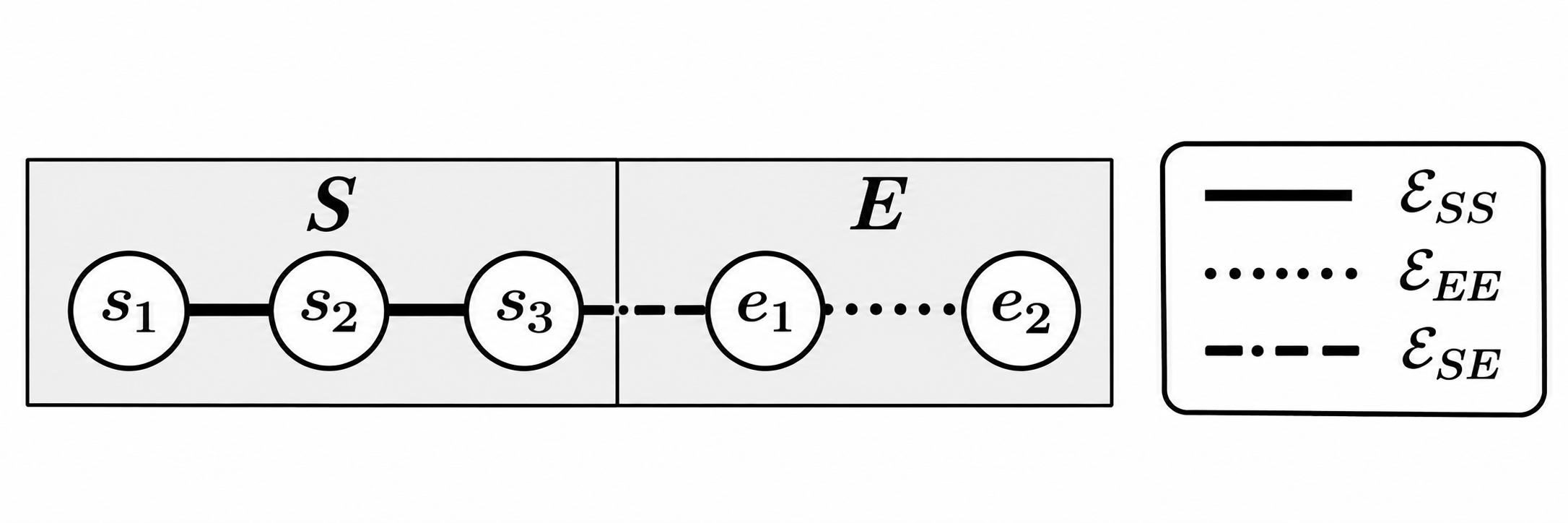}\caption{Partition of the graph edges.}\end{subfigure}
\caption{Schematic representation of the model. Solid, dotted, and dashed lines denote subsystem, environment, and interface interactions, respectively.}
\label{fig:model}
\end{figure}

In the canonical ensemble at inverse temperature $\beta$, the joint distribution is $P_\beta(\bm s,\bm e)=e^{-\beta\HT(\bm s,\bm e)}/Z_T(\beta)$. Thus
\begin{align}
P_\beta(\bm s)&=\frac{e^{-\beta\HS(\bm s)}W_\beta(\bm s)}{Z_T(\beta)},\label{eq:canMargEn}\\
W_\beta(\bm s)&=\sum_{\bm e}e^{-\beta[\HE(\bm e)+\HSE(\bm s,\bm e)]}.
\end{align}
If $W_\beta$ is constant, the marginal is Gibbsian with respect to $\HS$ at inverse temperature $\beta$. More generally, $W_\beta$ may distinguish configurations with the same internal energy. For such configurations, their marginal probability ratio is the ratio of their $W_\beta$ values.

In the microcanonical ensemble at total energy $U$, define
\begin{equation}
g_{\bm s}(u)=\#\{\bm e:\HE(\bm e)+\HSE(\bm s,\bm e)=u\}.
\end{equation}
Then
\begin{equation}
P_U(\bm s)=\frac{g_{\bm s}(U-\HS(\bm s))}{\Omega_T(U)},\label{eq:microMargEn}
\end{equation}
where $\Omega_T(U)$ is the total number of accessible composite microstates. The environmental multiplicity can therefore distinguish subsystem microstates with equal internal energy.

\section{Energy-shell symmetry and representability}
Let $g_S(h)=\#\{\bm s:\HS(\bm s)=h\}$. Define the projection that averages a distribution within each energy shell by
\begin{equation}
(\Pi_H f)(\bm s)=\frac{1}{g_S(h)}\sum_{\bm s':\HS(\bm s')=h}f(\bm s'),\qquad h=\HS(\bm s),
\end{equation}
and define
\begin{equation}
D_{\mathrm{shell}}(P)=\frac12\sum_{\bm s}|P(\bm s)-(\Pi_HP)(\bm s)|.
\end{equation}
This is the total-variation distance between $P$ and its shell average. It vanishes exactly when $P$ depends only on $\HS$.

\begin{definition}
A distribution $P$ has a positive superstatistical representation relative to $\HS$ if there is a probability measure $F$ on $[0,+\infty]$ such that
\begin{equation}
P(\bm s)=\int_{[0,+\infty]}\frac{e^{-\theta\HS(\bm s)}}{Z_S(\theta)}\,dF(\theta).
\label{eq:positiveMixEn}
\end{equation}
The point $\theta=+\infty$ is interpreted as the zero-temperature limit.
\end{definition}
Every such mixture is uniform within each energy shell, so $D_{\mathrm{shell}}=0$ is necessary. It is not sufficient: the weights across shells must also be moments of one positive measure.

\begin{proposition}[Exact energy-shell symmetry criteria]
For an accessible microcanonical energy $U$, $D_{\mathrm{shell}}(P_U)=0$ if and only if $g_{\bm s}(U-h)=g_{\bm s'}(U-h)$ whenever $\HS(\bm s)=\HS(\bm s')=h$. At finite canonical inverse temperature,
\begin{equation}
D_{\mathrm{shell}}(P_\beta)=0\quad\Longleftrightarrow\quad (I-\Pi_H)W_\beta=0,
\end{equation}
and
\begin{equation}
D_{\mathrm{shell}}(P_\beta)=\frac{1}{2Z_T(\beta)}\sum_{\bm s}e^{-\beta\HS(\bm s)}\left|[(I-\Pi_H)W_\beta](\bm s)\right|.
\end{equation}
\end{proposition}

When each connected component of the environmental subgraph is coupled to at most one subsystem spin and there are no fields, a change of variables $e_a\mapsto s_i e_a$ removes the anchor spin from all interface terms while preserving environmental interactions. Consequently $W_\beta$ is constant, and the canonical marginal is Gibbsian with respect to $\HS$; every accessible microcanonical marginal also has $D_{\mathrm{shell}}=0$.

For a nearest-neighbor chain with free boundaries, each environmental component has one anchor, so this result applies. On a periodic ring, an environmental path can connect both ends of the subsystem. For uniform couplings it contributes a factor proportional to $1+\tau s_1s_{N_S}$, where $\tau=\tanh^{N-N_S+1}(\beta K)$. Since $s_1s_{N_S}=(-1)^q$ for a homogeneous internal chain, the path preserves shell symmetry but changes the weights between energy levels and can violate log-convexity.

\begin{figure}[htbp]
\centering
\begin{subfigure}[t]{.47\linewidth}\centering\includegraphics[width=\linewidth,height=5.4cm,keepaspectratio]{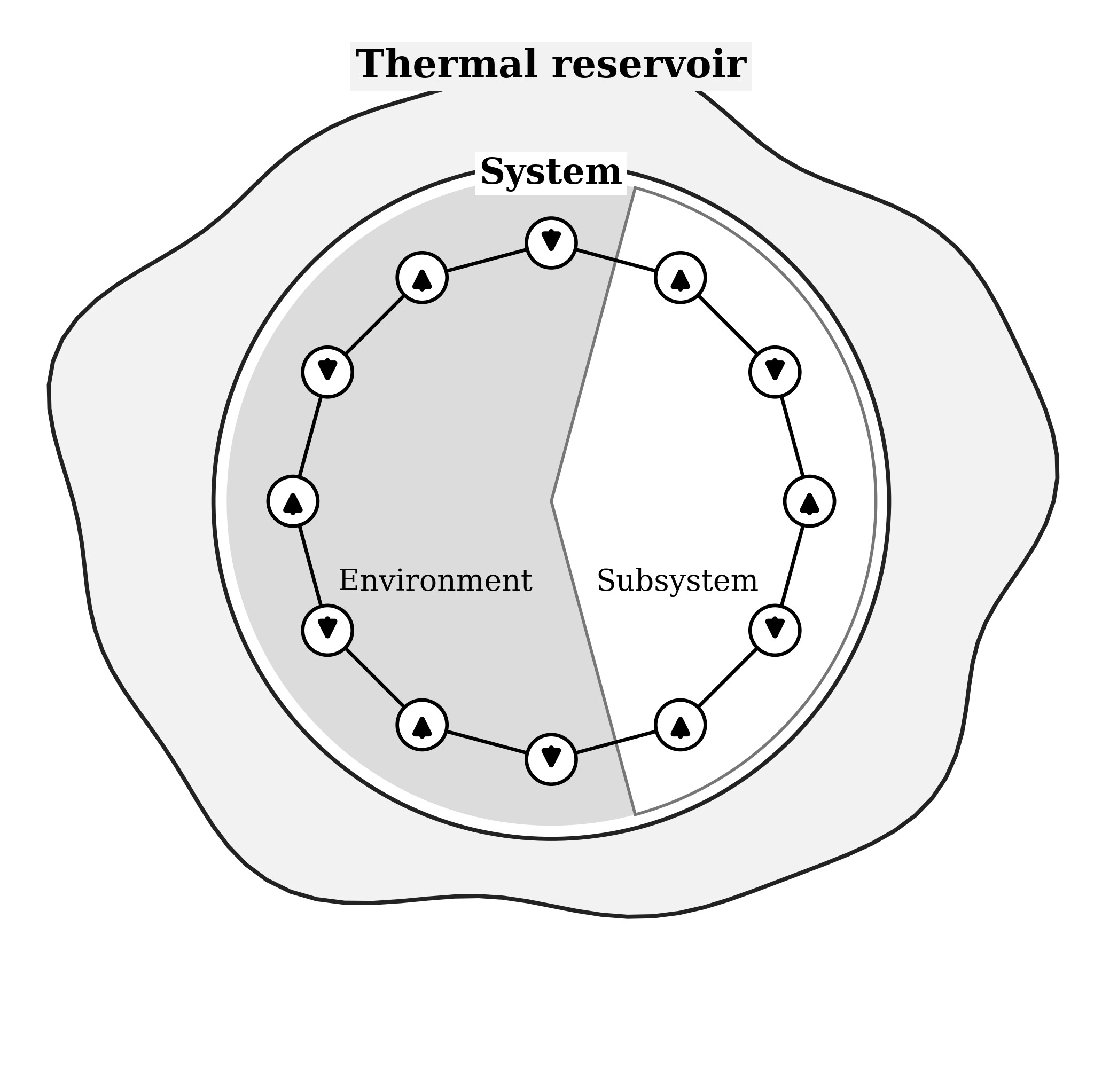}\caption{Periodic geometry.}\end{subfigure}\hfill
\begin{subfigure}[t]{.47\linewidth}\centering\includegraphics[width=\linewidth,height=5.4cm,keepaspectratio]{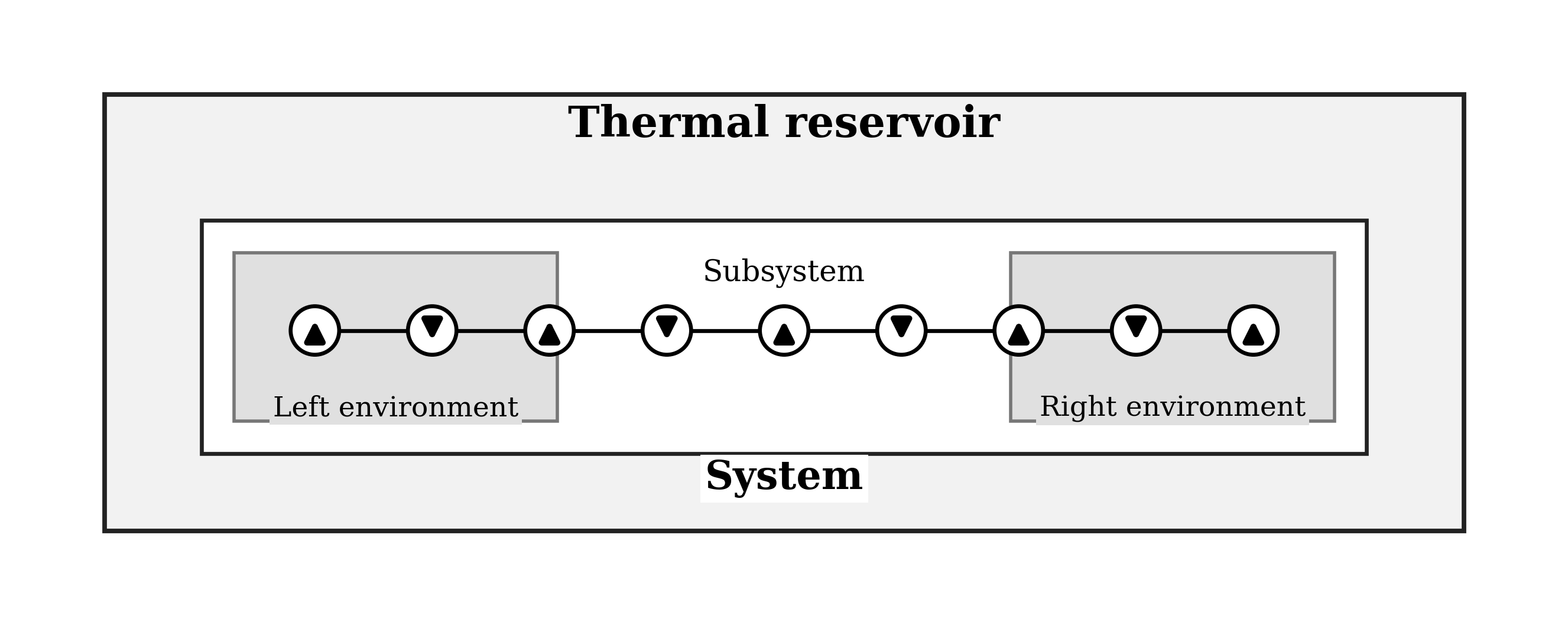}\caption{Open geometry.}\end{subfigure}
\caption{Subsystem--environment geometries with different boundary conditions.}
\label{fig:boundaries}
\end{figure}

\section{Microcanonical counterexample: the Far\'ias--Davis chain}
For a periodic chain of $N$ spins with $M$ domain walls and total energy $U=-J(N-2M)$, consider a block of $L$ spins with $q$ internal domain walls. The number of compatible environmental configurations is $\binom{N-L+1}{M-q}$, giving
\begin{equation}
P_U(\bm s)=\frac{\binom{N-L+1}{M-q}}{2\binom{N}{M}},\qquad \rho_q:=P_U(\bm s).
\label{eq:fariasEn}
\end{equation}
The weight depends on $\bm s$ only through $q$ and $\HS$, hence $D_{\mathrm{shell}}=0$. For three consecutive interior levels, set $n=N-L+1$ and $r=M-q$. Then
\begin{equation}
\frac{\rho_q^2}{\rho_{q-1}\rho_{q+1}}=\frac{(r+1)(n-r+1)}{r(n-r)}>1.
\end{equation}
These weights are log-concave, whereas any positive Gibbs mixture on equally spaced levels must be log-convex. Thus the marginal passes the shell-symmetry test but fails the positive-mixture test. For $N=12$, $L=4$, and $M=4$, the microstate weights are $(126,84,36,9)/990$, and $\rho_1^2/(\rho_0\rho_2)=14/9$.

\begin{figure}[htbp]
\centering
\includegraphics[width=\linewidth]{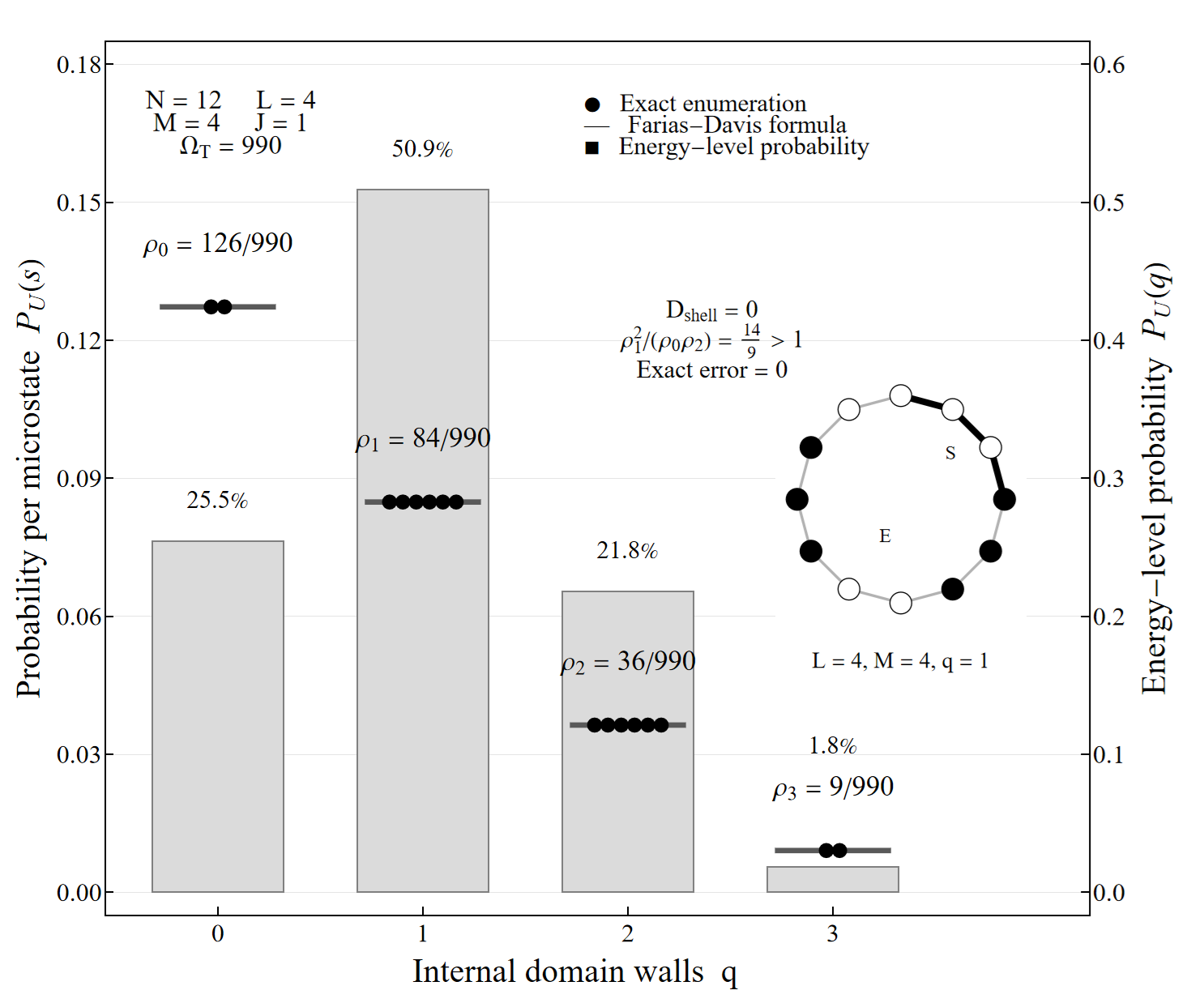}
\caption{Microcanonical chain ($N=12$, $L=4$, $M=4$): $D_{\mathrm{shell}}=0$, but the weights violate the log-convexity required for a positive mixture.}
\label{fig:farias}
\end{figure}

\section{Environmental connectivity and symmetry}
Take an open chain of four internal spins with fixed Hamiltonian
\begin{equation}
\HS(\bm s)=-J(s_1s_2+s_2s_3+s_3s_4),\qquad J>0.
\end{equation}
Let a single environmental spin $e_1$ couple with strength $K>0$ in three ways:
\begin{align}
H_{SE}^{(a)}&=-Ke_1s_1,& H_{SE}^{(b)}&=-Ke_1(s_1+s_4),& H_{SE}^{(c)}&=-Ke_1(s_1+s_3).
\end{align}
Writing $t=\tanh(\beta K)$, the conditional environmental weights are
\begin{align}
W_\beta^{(a)}&=2\cosh(\beta K),\\
W_\beta^{(b)}&=2\cosh^2(\beta K)(1+t^2s_1s_4),\\
W_\beta^{(c)}&=2\cosh^2(\beta K)(1+t^2s_1s_3).
\end{align}
Case (a) is Gibbsian. In (b), $s_1s_4=(-1)^q$, so $D_{\mathrm{shell}}=0$, but $\rho_2^2/(\rho_1\rho_3)=((1+t^2)/(1-t^2))^2>1$, ruling out a positive mixture. In (c), $s_1s_3$ is not determined by $\HS$: equal-energy states can have unequal probabilities, so $D_{\mathrm{shell}}>0$. These examples show that interface geometry can produce two distinct obstructions even with the same number of environmental links.

\begin{figure}[htbp]
\centering
\begin{subfigure}[t]{.32\linewidth}\centering\includegraphics[width=\linewidth]{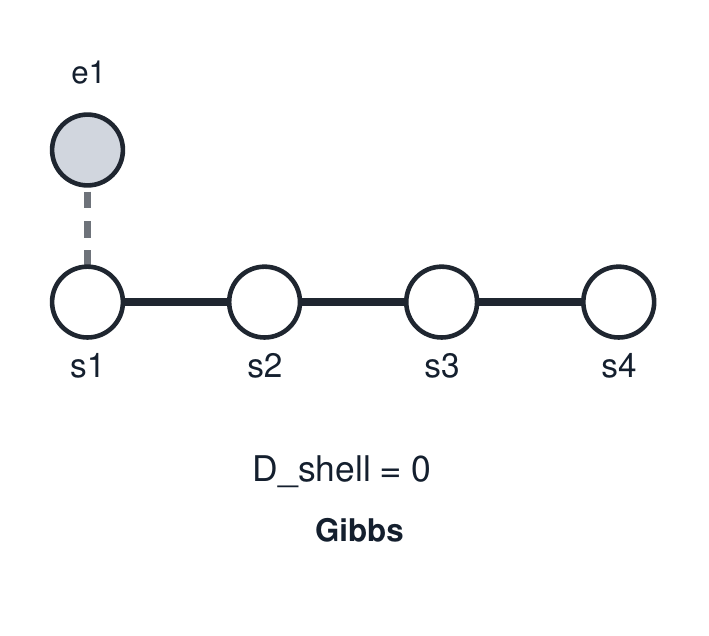}\caption{Single anchor: Gibbsian.}\end{subfigure}\hfill
\begin{subfigure}[t]{.32\linewidth}\centering\includegraphics[width=\linewidth]{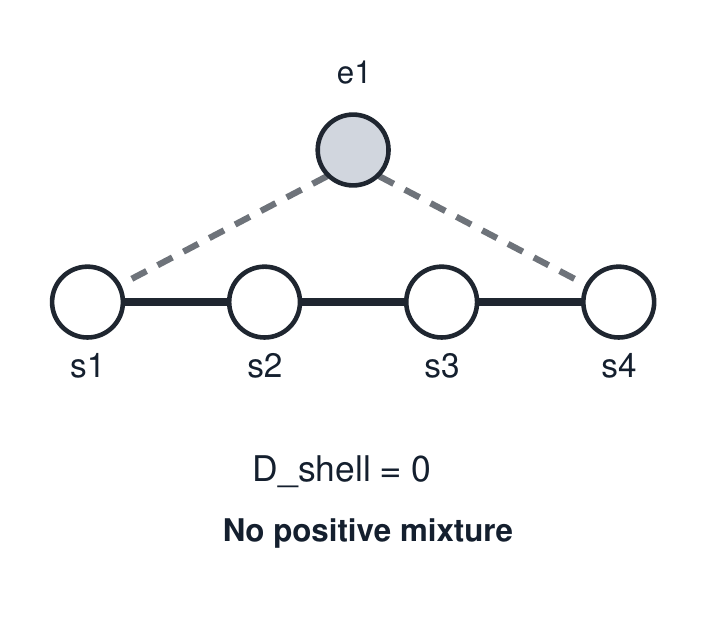}\caption{Endpoint bridge: no positive mixture.}\end{subfigure}\hfill
\begin{subfigure}[t]{.32\linewidth}\centering\includegraphics[width=\linewidth]{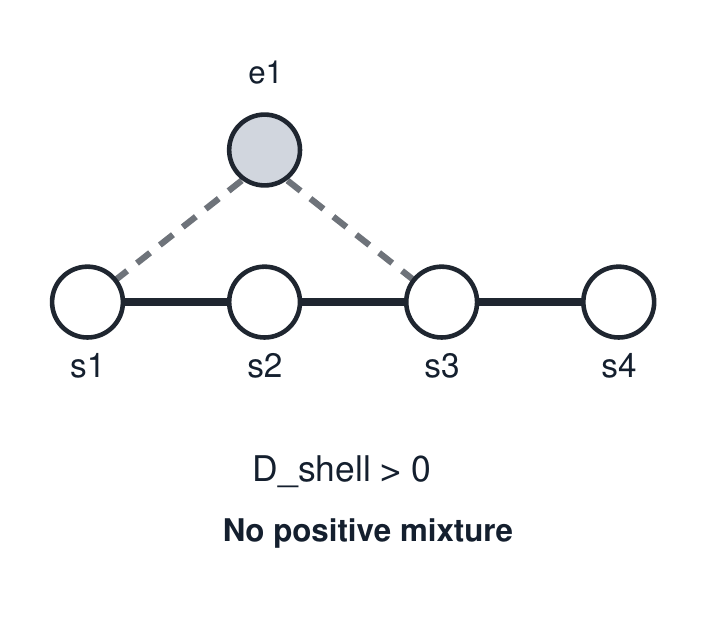}\caption{Asymmetric anchor: $D_{\mathrm{shell}}>0$.}\end{subfigure}
\caption{Three environmental geometries with the same internal Hamiltonian and one environmental spin.}
\label{fig:connectivity}
\end{figure}

More generally, expand $W_\beta$ in the Fourier--Walsh basis \cite{odonnell2014},
\begin{equation}
W_\beta(\bm s)=\sum_{A\subseteq S}\widehat W_A(\beta)\prod_{i\in A}s_i.
\end{equation}
Expanding each Ising edge factor and summing over environmental spins leaves only subgraphs with even degree at every environmental vertex. Paths through the environment can therefore induce effective products of subsystem spins. A nonconstant term does not automatically imply $D_{\mathrm{shell}}>0$; one must check whether it distinguishes states within an internal energy shell.

For a homogeneous internal tree with $m$ edges, set $x_e=s_is_j$, so $\HS=-J\sum_e x_e$. In zero field, write
\begin{equation}
\ln W_\beta=c_\varnothing+\sum_{\varnothing\ne B\subseteq\mathcal E(S)}c_B\prod_{e\in B}x_e.
\end{equation}
\begin{theorem}[Symmetry under edge permutations]
At finite temperature, the marginal depends only on $\HS$ if and only if $c_B=c_{B'}$ whenever $|B|=|B'|$.
\end{theorem}
This follows because dependence only on $\HS$ is equivalent to invariance under permutations of the edge variables, and the Walsh expansion is unique.

\section{Moment criteria and exact examples}
For a homogeneous chain with $m$ edges, the levels are $E_q=-J(m-2q)$ with degeneracies $g_q=2\binom{m}{q}$. If $D_{\mathrm{shell}}=0$, let $\rho_q$ be the probability of each microstate at level $E_q$. Under the substitution $x=e^{-2J\theta}$, a positive mixture is equivalent to
\begin{equation}
\rho_q=\int_0^1x^q\,d\nu(x),\qquad d\nu(x)=\frac{dF(\theta(x))}{2(1+x)^m}.
\end{equation}
The truncated Hausdorff moment theorem gives necessary and sufficient matrix-positivity conditions \cite{curto1991,schmudgen2017}. Here the sequence is finite and unnormalized: multiplying all $\rho_q$ by the same positive constant does not affect any of the required positive-semidefinite conditions. For $m=2k$:
\begin{equation}
(\rho_{i+j})_{i,j=0}^{k}\succeq0,\qquad (\rho_{i+j+1}-\rho_{i+j+2})_{i,j=0}^{k-1}\succeq0.
\end{equation}
For $m=2k+1$:
\begin{equation}
(\rho_{i+j+1})_{i,j=0}^{k}\succeq0,\qquad (\rho_{i+j}-\rho_{i+j+1})_{i,j=0}^{k}\succeq0.
\end{equation}
These conditions decide the finite moment problem exactly; they are stronger than checking a single log-convexity inequality.

If environmental decorations factor as $W_\beta\propto\prod_e(1+t_\beta x_e)$, then $1+t_\beta x_e=\sqrt{1-t_\beta^2}\exp[\operatorname{arctanh}(t_\beta)x_e]$ and the marginal is Gibbsian at $\beta_{\mathrm{ef}}=\beta+\operatorname{arctanh}(t_\beta)/J$.

For a chain whose two ends are connected by an environmental path of length $\ell\geq2$ and coupling $K$, let $t_\beta=\tanh^\ell(\beta K)$. Then
\begin{equation}
\rho_q\propto e^{\beta J(m-2q)}[1+t_\beta(-1)^q].
\end{equation}
For $m\geq3$ and $\beta,K>0$, $\rho_2^2/(\rho_1\rho_3)=((1+t_\beta)/(1-t_\beta))^2>1$, so no positive mixture exists. For $m=2$, representable parameter regimes can occur.

Now consider a symmetric four-spin star with center $s_0$, leaves $s_1,s_2,s_3$, and $\HS=-J\sum_{i=1}^3s_0s_i$. Connect each pair of leaves by an independent environmental path of length $\ell\geq2$ and coupling $K$. With $x_i=s_0s_i$, tracing out each path gives
\begin{equation}
W_\beta(\bm s)\propto\prod_{1\leq i<j\leq3}(1+t_\beta x_ix_j),\qquad t_\beta=\tanh^\ell(\beta K).
\end{equation}
Let $a_\beta=\operatorname{arctanh}(t_\beta)$. Since $\sum_{i<j}x_ix_j=\tfrac12[(\HS/J)^2-3]$, the marginal is
\begin{equation}
P_\beta(\bm s)\propto\exp\left[-\beta\HS(\bm s)+\frac{a_\beta}{2J^2}\HS(\bm s)^2\right].
\end{equation}
Define
\begin{equation}
\eta_\beta=\frac1J\operatorname{arsinh}\left(\frac12\sqrt{e^{4a_\beta}-1}\right).
\end{equation}
On the four levels $\HS\in\{-3J,-J,J,3J\}$, $\exp[a_\beta\HS^2/(2J^2)]\propto\cosh(\eta_\beta\HS)$. Therefore the marginal is a sum of two Boltzmann factors with inverse temperatures $\theta_\pm=\beta\pm\eta_\beta$. If $\eta_\beta\leq\beta$, both are nonnegative and normalization gives positive mixture weights $w_\pm=Z_S(\theta_\pm)/[Z_S(\theta_-)+Z_S(\theta_+)]$.

\begin{proposition}[Exact mixture criterion for the star]
Set $x=\beta J$ and $y=\eta_\beta J$. For the microstate weights $\rho_q$ at $E_q=-J(3-2q)$, $q=0,1,2,3$, a positive measure $\nu$ on $[0,1]$ satisfying $\rho_q=\int_0^1z^q\,d\nu(z)$ exists if and only if $y\leq x$. Equivalently, the marginal has a positive Gibbs-mixture representation at nonnegative inverse temperatures if and only if $\eta_\beta\leq\beta$.
\end{proposition}
Indeed, up to a common factor, $\rho_q=C e^{x(3-2q)}\cosh(y(3-2q))$. Substitution into the odd-order Hausdorff matrices gives determinants proportional to $\cosh(3y)-\cosh y$ and, for the second matrix, to
\begin{equation}
(e^{2x}-e^{2y})(e^{2x}-e^{-2y}).
\end{equation}
For $y>0$, positivity requires $x\geq y$. Conversely, when $x\geq y$, both matrices are positive semidefinite, so the Hausdorff conditions prove the claim. If $\eta_\beta>\beta$, no other positive temperature distribution can restore representability.

\begin{figure}[htbp]
\centering
\includegraphics[width=1\linewidth]{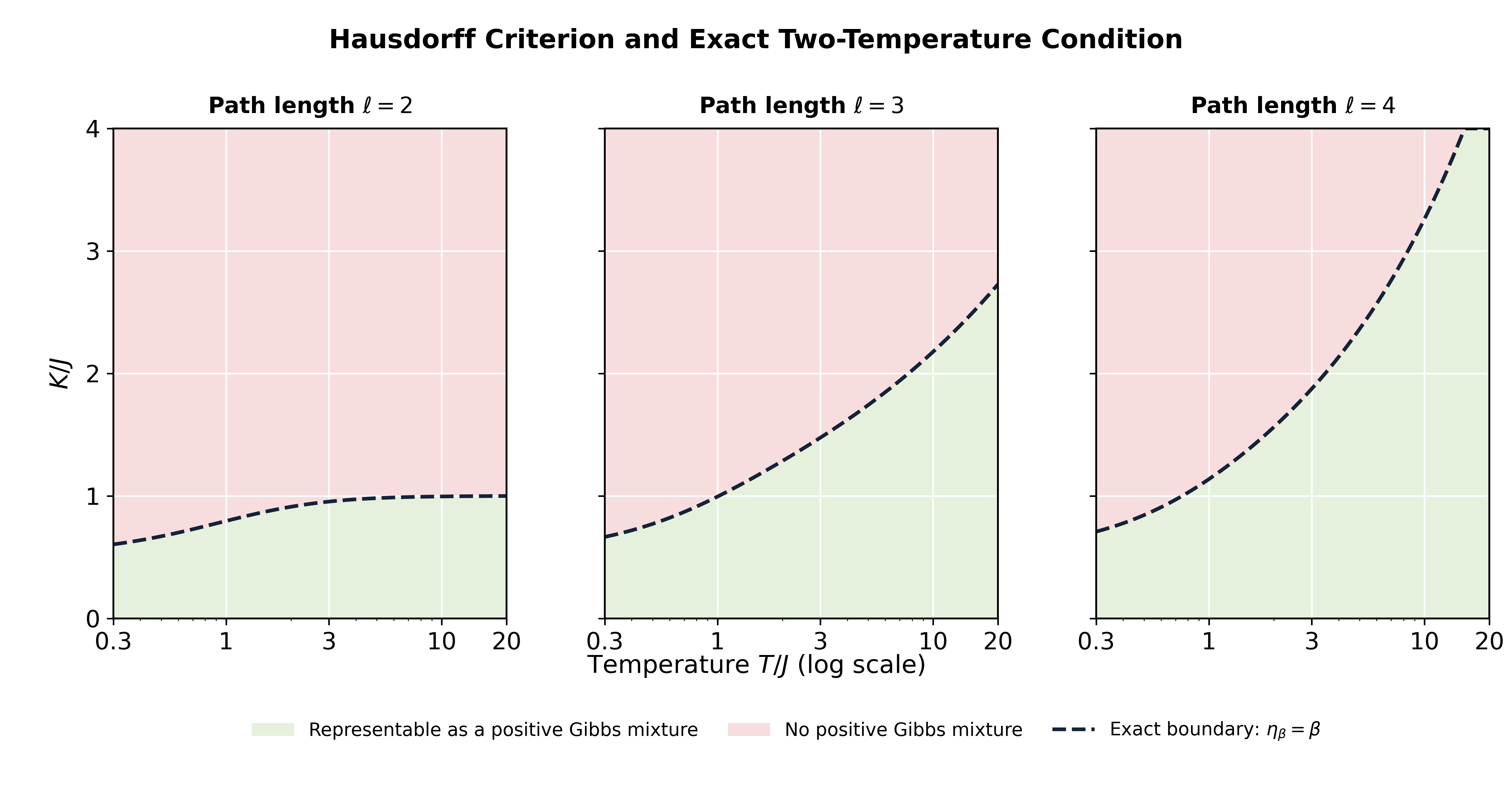}
\caption{Representability of the symmetric-star marginal by positive Gibbs mixtures. Green marks parameters satisfying the exact criterion $\eta_\beta\leq\beta$; red marks parameters with $\eta_\beta>\beta$. The dashed curve is the analytic boundary $\eta_\beta=\beta$, shown for three environmental path lengths.}
\label{fig:star-hausdorff}
\end{figure}

For $J=K=1$, $\beta=(\ln3)/2$, and $\ell=3$, the chain with $m=2$ has weights $(27,7,3)/88$ and satisfies the moment conditions. The chain with $m=3$ has weights $(243,63,27,7)/1040$ and violates log-convexity. In contrast, the symmetric star has weights $(243/896,7/128,7/384,9/896)$ and satisfies both Hausdorff matrix conditions. Figure~\ref{fig:star-hausdorff} visualizes the exact criterion $\eta_\beta\leq\beta$ over $T/J\in[0.3,20]$ and $K/J\in[0,4]$ for $\ell=2,3,4$. The boundary and the classification follow analytically from the proposition above; the plot is illustrative and is not an independent numerical validation. The expansion of the representable region with $\ell$ refers only to the displayed finite-model parameter range.

Figure~\ref{fig:star-hausdorff} displays the representable and nonrepresentable regions implied by the analytic criterion.

\section{Discussion and conclusions}
Finite subsystem marginals require two separate tests. If $D_{\mathrm{shell}}>0$, no mixture of Gibbs distributions based only on $\HS$ can reproduce the marginal. If $D_{\mathrm{shell}}=0$, the microstate weights must still come from one positive measure. Discrete log-convexity can rule this out, while truncated Hausdorff matrices decide the complete problem for the equally spaced spectra considered here.

The graph examples show that environmental connectivity can affect these tests independently. A component with one anchor yields a Gibbsian marginal under the stated assumptions. A bridge between the chain endpoints preserves shell symmetry but can produce weights incompatible with any positive mixture. An asymmetric anchor breaks shell symmetry directly. The symmetric star provides an exact non-Gibbsian example whose positive representability holds precisely when $\eta_\beta\leq\beta$. The analysis is finite and structural: it does not classify all graphs or infer thermodynamic-limit behavior.

\appendix
\section{Relation to the Far\'ias--Davis fundamental-temperature criterion}
Far\'ias and Davis express the mixture hypothesis as a Laplace transform of a positive measure,
\begin{equation}
\rho(E)=\int_{\mathcal B}e^{-\beta E}\,d\mu(\beta),\qquad d\mu(\beta)\geq0.
\end{equation}
For a normalized Gibbs mixture, the factor $1/Z_S(\beta)$ is absorbed into $d\mu$. Define the tilted measure $d\pi_E(\beta)=e^{-\beta E}d\mu(\beta)/\rho(E)$ and $\beta_F(E)=-\partial_E\ln\rho(E)=\langle\beta\rangle_E$. Then
\begin{equation}
\frac{d\beta_F}{dE}=-\operatorname{Var}_E(\beta)\leq0,\qquad \partial_E^2\ln\rho(E)=\operatorname{Var}_E(\beta)\geq0.
\end{equation}
For equally spaced levels $E_q=E_0+q\Delta$, this implies
\begin{equation}
\rho_q^2\leq\rho_{q-1}\rho_{q+1}.
\end{equation}
The same inequality follows directly from Cauchy--Schwarz. It is a necessary three-level test, not a complete characterization of a positive mixture. In the microcanonical chain example, $\rho_1^2/(\rho_0\rho_2)=14/9>1$, so the condition fails. These are microstate weights; aggregate level probabilities must first be divided by their degeneracies.

For non-equally spaced energies $E_0<E_1<E_2$, set $t=(E_1-E_0)/(E_2-E_0)$. Convexity requires $\rho(E_1)\leq\rho(E_0)^{1-t}\rho(E_2)^t$. Such inequalities can disprove representability, but satisfying them alone does not establish a positive measure; the corresponding complete moment conditions are still required.

\end{document}